\documentclass[prb,twocolumn,altaffilletter,nolongbibliography,numerical,flushbottom,secnumarabic,superscriptaddress,floatfix]{revtex4-2}

\usepackage{graphicx}
\usepackage{subcaption}
\usepackage{braket}
\usepackage{dsfont}  
\usepackage{comment}
\usepackage[normalem]{ulem}
\usepackage[title]{appendix}
\usepackage{amsmath,mathtools,amsthm,amssymb,pifont}
\usepackage[utf8]{inputenc}
\usepackage[american]{babel}
\usepackage{graphicx,xcolor,bbold,titlesec}
\usepackage{braket}
\usepackage{MnSymbol}
\usepackage{scalerel}

\usepackage[breaklinks, pdftex, hyperfootnotes=true, pdfpagelabels, bookmarks, pageanchor]{hyperref}
\def\less{\scaleto{<}{3pt}}
\def\more{\scaleto{>}{3pt}}
\newcommand{\bfa}{{\bf a}}

\newcommand{\bfr}{{\bf r}}
\newcommand{\bfn}{{\bf n}}
\newcommand{\bfx}{{\bf x}}
\newcommand{\bfl}{{\boldsymbol{\lambda}}}

\hypersetup{%
	colorlinks=true, linktocpage=true, pdfstartpage=1, pdfstartview=FitH, pdfborder={0 0 0},%
	breaklinks=true, pdfpagemode=UseNone, pageanchor=true, pdfpagemode=UseOutlines,%
	plainpages=false, bookmarksnumbered, bookmarksopen=true, bookmarksopenlevel=1,%
	hypertexnames=true, pdfhighlight=/O,
	urlcolor=red, linkcolor=red, citecolor=red,
	}
\usepackage{orcidlink}

\graphicspath{ {./figures/} }

\begin{document}

\newcommand{\titleinfo}{The BEC to hard rods interaction quench: stationary state correlations}
\title{\titleinfo}

\author{Oleksandr Gamayun\,\orcidlink{0000-0002-2889-8487}}
\affiliation{London Institute for Mathematical Sciences, Royal Institution, 21 Albemarle St., London W1S 4BS}

\author{Wiktor Kalinowski}
\affiliation{Faculty of Physics, University of Warsaw, Pasteura 5, 02-093 Warsaw, Poland}

\author{Mi{\l}osz Panfil\,\orcidlink{0000-0003-1525-4700}}
\affiliation{Faculty of Physics, University of Warsaw, Pasteura 5, 02-093 Warsaw, Poland}

\begin{abstract}
We study the nonequilibrium dynamics of a one-dimensional Bose gas following the sudden turning on of the hard rod interactions. Following the quench action formalism we show that the stationary quasiparticle distribution has a Cauchy form and derive an explicit analytical expression for the static density structure factor in this state. As the quench parameter crosses a critical value, the spatial decay of density correlations undergoes a Kirkwood crossover from non-oscillatory to oscillatory. The correlation length reaches its minimal value at the transition.
\end{abstract}

\maketitle

\section{Introduction}

How isolated quantum many-body systems approach thermal equilibrium
remains one of the fundamental questions of contemporary physics. A
closed system evolves unitarily and retains information about its
initial state, yet local observables can relax to stationary values.
The eigenstate thermalization hypothesis and its connection to quantum
chaos explain how these values can agree with thermal predictions in
generic interacting systems~\cite{DAlessioEtAl2016}. Related questions
about relaxation and the spreading of correlations arise across
condensed matter, quantum field theory, and quantum
circuits~\cite{DAlessioEtAl2016,CalabreseCardy2016,NahumEtAl2017}.

Low-dimensional systems have been especially fruitful in addressing the question of thermalization 
because they bring together analytical methods based on quantum integrability,
numerical methods based on tensor networks, and experiments with
ultracold atoms and other quantum simulators. Tensor-network methods
make it possible to follow real-time evolution in one-dimensional
models~\cite{Vidal2004}, while experiments such as the quantum Newton's
cradle have shown how strongly the dynamics of an isolated gas can
depart from conventional thermalization~\cite{KinoshitaWengerWeiss2006}.
These studies have helped establish several approaches to
nonequilibrium physics. The generalized Gibbs ensemble incorporates
the conserved quantities that constrain an integrable stationary
state~\cite{RigolEtAl2007} while generalized hydrodynamics describes the
large-scale evolution of inhomogeneous
states~\cite{CastroAlvaredoDoyonYoshimura2016,BertiniEtAl2016}. Furthermore, the quench
action determines the stationary macrostate of a homogeneous quench
from the overlaps of the initial state with post-quench
eigenstates~\cite{CauxEssler2013,Caux2016}.

An important problem is to determine how the interaction switched on
by a quench shapes spatial correlations in the stationary state. Even
when the stationary state is known, it can be
difficult to compute the correlation function at arbitrary separation.
Landmark results for the anisotropic Heisenberg chain and the
Lieb--Liniger gas show that the stationary state can be obtained
exactly for particular interaction
quenches~\cite{WoutersEtAl2014,DeNardisEtAl2014}. In these interacting
models the passage from the stationary macrostate to a two-point
function generally requires the evaluation and summation of many-body
matrix elements. The corresponding calculation is much simpler in
free theories, where Wick's theorem reduces the relevant correlations
to one-particle data. In this work we study a quantum hard-rod gas,
for which both the post-quench macrostate and its spatial density
correlations can be determined exactly.

The quantum hard-rod gas is particularly suitable for this purpose.
Its equilibrium thermodynamics has a simple description in terms of
the available length $L_f=L-Na$, where $N$ is the number of rods, $L$
is the system length, and $a$ is the rod length. The replacement of
$L$ by $L_f$ is the one-dimensional version of the excluded-volume
correction familiar from the van der Waals
equation~\cite{Tonks1936,MazzantiEtAl2008}. Density correlations in
physical coordinates retain the cumulative shifts due to the rod
length. This effect is visible in the dynamical structure factor,
which has been studied by numerical and exact form-factor
methods~\cite{MottaEtAl2016,KiedrzynskiWitkowskaPanfil2026,gamayun2026exact}.
Here we ask how a finite excluded length changes stationary density
correlations relative to the quench from a Bose--Einstein condensate
(BEC) to pointlike hard-core
bosons~\cite{DeNardisEtAl2014,Brockmann2014Odd,KormosColluraCalabrese2014}.

Specifically, we consider an \emph{interaction quench} in which the pointlike bosons
of a uniform BEC are assigned a finite rod length $a$. The initial
state for the hard-rod evolution is the normalized projection of the
condensate onto configurations without overlapping rods. The overlaps
with hard-rod eigenstates reduce to those of the
BEC-to-Tonks--Girardeau quench in the available length $L_f$.
Applying the quench action gives a Cauchy quasiparticle filling with
rapidity scale $\lambda_0=2\rho_0/(1-\rho_0a)$, where $\rho_0=N/L$
is the particle density. 

We use this filling to evaluate the
Fredholm determinant for the stationary density correlations and
express the pair correlation as a sum over the distributions of
successive neighbour distances. 
The large-distance connected correlations have an exponential
envelope, whose decay length depends non-monotonically on the packing
fraction $\rho_0 a$. Below $\rho_0a_c\simeq 0.2178$ the leading decay
is non-oscillatory, whereas above this value it exhibits damped oscillations.
At fixed density the correlation length is minimal
at the crossover, so the exponential decay rate is largest at the onset of
oscillations. This change in the asymptotic form of the pair
correlation is familiar from studies of fluids, 
where it is known as a Kirkwood
crossover~\cite{FisherWidom1969,LeoteDeCarvalhoEvans1994}.

In the thermal Lieb--Liniger gas, Kl\"umper and P\^a\c{t}u found an
analogous onset of damped oscillations even in the equal-time density
correlation in a thermal state. At intermediate coupling the dominant inverse correlation
length acquires an imaginary part as the temperature is
raised~\cite{KlumperPatu2014}. The sharp minimum of the hard-rod
correlation length also has a dynamical counterpart in the thermal
transverse-field Ising chain~\cite{CsepanyiEtAl2026}. Namely, the correlation length of the order-parameter correlation measured along a fixed space-time ray $x/t=\zeta$ develops a sharp minimum as the
transverse field is varied.

The rest of our work is organized as follows. In
Sec.~\ref{sec:hard-rods} we introduce the hard-rod model and the
ingredients needed to characterize the stationary state.
In Sec.~\ref{sec:BEC} we define the projection of the BEC onto the
hard-rod Hilbert space. In Sec.~\ref{sec:QA} we calculate the exact
overlaps and determine the stationary filling by the quench action.
In Sec.~\ref{sec:corr} we evaluate the stationary density--density
correlation function and identify the crossover between
non-oscillatory and oscillatory decay. In the three appendices we provide additional explanations pertaining to the sum rule for the overlaps, determination of the saddle point and the asymptote of the Fredholm determinants.

\section{Hard rods gas and the quench dynamics}~\label{sec:hard-rods}
The hard rods gas of $N$ bosonic particles is described by the following Hamiltonian
\begin{equation} \label{Hamiltonian}
	H = \sum_{j=1}^N \hat{p}_j^2 + \sum_{j < k} V(r_j - r_k), \quad V(r) = \begin{cases}
		\infty,  & |r| \leq a, \\
		0,  & |r| > a,
	\end{cases}
\end{equation}
with $a$ being the rod length and $\hat{p}_j = -i \partial_{r_j}$ with $\hbar = 2m = 1$. The exact many-body wavefunctions $\psi(\bfr | \bfl) = \langle \bfr | \bfl \rangle$ of the model are parametrized in terms of the rapidities $\bfl$. Here and in the following we use the notation $\bfl = \{\lambda_1, \dots, \lambda_N\}$ for sets. In the fundamental domain $\mathcal{D}_a^N = \{ \bfr \in \mathbf{R}^N: r_{j-1} +a < r_j \}$ the eigenfunctions take the form of the Slater determinant
\begin{equation} \label{wavefunction}
	\psi(\bfr | \bfl) = \det \left(e^{i \lambda_j (r_k - (k-1)a)}\right).
\end{equation}
In the domains with different ordering of the coordinates the wavefunctions follow the bosonic statistics and are zero whenever for any two coordinates $|r_j - r_k| \leq a$. 
The energy and momentum of the eigenstate are 
\begin{equation}
	E_{\bfl} = \sum_{j=1}^N \lambda_j^2, \qquad P_{\bfl} = \sum_{j=1}^N \lambda_j,
\end{equation}

We note that in the $a\rightarrow 0$ limit the model reduces to a gas of hard-core particles, the Tonks-Girardeau gas, with the wavefunctions vanishing whenever any two coordinates coincide.

Confining the particles to a finite length $L$ with periodic boundary conditions leads to the quantisation of the rapidities. This takes the usual form of the Bethe equations 
\begin{equation}
	\lambda_j = \frac{2\pi}{L}I_j + \sum_{k \neq j}^N \theta(\lambda_j - \lambda_k)
\end{equation}
which with the hard rods phase shift $\theta(\lambda) = - a\lambda$ are solved by
\begin{equation} \label{Bethe}
	\lambda_j = \frac{2\pi}{L_f} n_j - \frac{a P_{\bfl}}{L_f},
\end{equation}
where $L_f = L - Na$ is the effective reduced length accessible to the hard rod particles. The quantum numbers for $N$ odd are integers, while for $N$ even are half-odd integers.

The exact non-equilibrium dynamics of the many-body state after the quantum quench is
\begin{equation}
	|\phi(t)\rangle = \sum_{\bfl} c_{\bfl} e^{- i E_{\bfl} t} |\bfl \rangle,
\end{equation}
where $c_{\bfl} = \langle \bfl | \phi_0\rangle$ is the overlap between the initial state and the eigenstates of the Hamiltonian. In our case these are the BEC state and the eigenstates of the hard rods Hamiltonian~\eqref{Hamiltonian} respectively. 
Equipped with the exact overlaps, one has access to the full dynamics of the model. For example, time evolution of an observable $\mathcal{O}$ is
\begin{equation}
	\langle \mathcal{O}(t) \rangle = \sum_{\bfl, \bfl'} e^{i (E_{\bfl'}-E_\bfl)t} c_{\bfl'}^* c_{\bfl}  \langle \bfl' | \mathcal{O} | \bfl \rangle.
\end{equation}

Specifically, we can ask about the value that the time-averaged observable, 
\begin{equation}
    \overline{\braket{\mathcal{O}(t)}}_T=\frac{1}{T}\int_t^{t+T} dt' \: \langle \mathcal{O}(t') \rangle,
\end{equation}
attains at large times $t\gg T$. In the thermodynamically large system it is described by the stationary state
\begin{equation}
    \lim_{\substack{t, T \rightarrow \infty \\ T/t \rightarrow 0}} \lim_{\rm th} \overline{\braket{\mathcal{O}(t)}}_T = \langle \rho^{\rm st} | \mathcal{O} |\rho^{\rm st} \rangle, 
\end{equation}
that can be obtained from the quench action method \cite{CauxEssler2013,Caux2016}.

\section{BEC state and its embedding into the hard rods system} \label{sec:BEC}

We discuss now some peculiarities of the quench in which the rods length is increased. 

In the periodic geometry it is convenient to consider a partially ordered domain 
\begin{equation}
	\mathcal{D}_a^{N, L} = \{ \bfr \in D_a^N: 0 < r_1 < L, r_{j+1} < r_1 + L_f + j a \},
\end{equation}
where the additional upper bound on $r_{j+1}$ ensures that $N$ particles of length $a$ fit into the interval of length $L$. Its volume is ${\rm vol}(D_a^{N, L}) = L L_f^{N-1}/(N-1)!$ with factor $L$ reflecting the translational invariance: the first coordinate can be chosen arbitrarily on an interval $[0, L]$. The combinatorial factor reflects the partial ordering (on the periodic geometry) of the coordinates.

Working with the partially ordered configuration spaces, the BEC wavefunction is a constant function on
\begin{equation}
	\mathcal{D}^{N, L} \equiv \mathcal{D}_{a=0}^{N, L} =  \{\bfr \in [0, L]^N : r_j < r_{j+1} < r_1 + L \},
\end{equation}
of volume $L^N/(N-1)!$. The hard rods domain $\mathcal{D}_{a}^{N,L}$ is a proper subset of $\mathcal{D}^{N, L}$ and the hard rods' wavefunction vanishes exactly in the complement of $\mathcal{D}_{a}^{N,L}$. This implies that we cannot expand the BEC wavefunction faithfully with the hard rods eigenfunctions. To formalize this irreversible loss of information, we introduce the projection operator $P_a : \mathcal{D}^{N, L} \rightarrow \mathcal{D}^{N, L}$ such that $(P_a\psi)(\bfr)$ is a function equal to its original value on $\mathcal{D}_a^N$ and zero on its complement.  The overlaps between the BEC state and the hard rods state are then defined as
\begin{equation}
	\bar{c}_\bfl = \frac{\langle \bfl | P_a | {\rm BEC}\rangle}{\sqrt{\langle \bfl | \bfl\rangle \langle {\rm BEC} | {\rm BEC} \rangle}}.
\end{equation}
The overlaps obey now the sum rule
\begin{equation} \label{sum_rule}
	\sum_{\bfl} |\bar{c}_{\bfl}|^2 = \langle {\rm BEC} | P_a | {\rm BEC}\rangle = \left(\frac{L_f}{L}\right)^{N-1} < 1,
\end{equation}
with the resulting factor an effect of the excluded length implemented by the projection operator. 

The physical interpretation of this is the following. Turning on the very strong repulsive interaction between otherwise non-interacting particles leads to a large separation of energy scales between the parts of the wavefunction in which the coordinates do not overlap and those with a spatial overlap. The latter are subsequently excluded from further considerations. Rationale for this would be for example that the resulting particles are of such high energy that they decouple from the trapping potential in a cold-atom experiment. We note that once the projection is taken into account, the remaining dynamics is unitary.

In the following, to simplify the presentation, we normalize the overlaps with respect to the projected state, namely
\begin{equation}
	c_\bfl = \frac{\langle \bfl | P_a | {\rm BEC}\rangle}{\sqrt{\langle \bfl | \bfl\rangle \langle {\rm BEC} | P_a | {\rm BEC} \rangle}},
\end{equation}
with relation $c_{\bfl}  = (L/L_f)^{(N-1)/2} \bar{c}_\bfl$. The new overlaps obey now the sum rule with the identity, see Appendix~\ref{sumrule}. Furthermore, any expectation value computed with respect to these overlaps can be transferred to the original ones by multiplying with factor $(L_f/L)^{N-1}$. 

\section{Exact overlaps and the quench action} \label{sec:QA}

The overlaps between the projected BEC state $P_a | {\rm BEC}\rangle$ and the hard rods eigenstates can be evaluated exactly. We first introduce the notion of {\em integrable} states \cite{piroli2017integrable, chen2020exact}. These are states annihilated by all {\rm odd} conserved charges. In an analogy with the Lieb-Liniger model their rapidities are of the form
\begin{equation}
	\bfl = \bfl^+ \cup \bfl^-, \qquad 
	\bfl = \{0\} \cup \bfl^+ \cup \bfl^-.
\end{equation}
The cardinality of sets $\bfl^\pm$ equals $n$ where $n = N/2$ for even $N$ and $n = (N-1)/2$ for odd $N$. Moreover $\bfl^- = - \bfl^+$ and $\bfl^+$ contains only positive rapidities. The resulting wavefunction is symmetric under the spatial parity transformation $r_j \rightarrow -r_j$.

The BEC state is also symmetric under the spatial parity transformation and therefore it has nonzero overlap only with the integrable states. The actual overlaps for the hard rods gas can be computed from the analogous overlaps in the Tonks-Girardeau gas as we will now show.

\subsection{Hard rods coordinates}

The hard rods wavefunction~\eqref{wavefunction} in the hard rods coordinates $\bfx = \bfr - \bfa$, where $\bfa = (0, 1, \dots, N-1) a$, and constrained to the fundamental domain, has the Tonks-Girardeau form
\begin{equation} \label{psi_TG}
	\psi(\bfx | \bfl) = \det \left(e^{i \lambda_j x_k} \right).
\end{equation}
The difference from the Tonks-Girardeau gas is in the quantization conditions~\eqref{Bethe}. Specifically, for states of zero momentum the hard rods coordinate transformation maps exactly the wavefunction of the hard rods in the system of length $L$ to a wavefunction of the Tonks-Girardeau gas in a system of length $L_f$. However, the domains of the two functions are different. For the hard rods, the resulting domain follows from performing the hard rods transformation on the set $\mathcal{D}_a^{N, L}$. The result is
\begin{equation}
	\bar{\mathcal{D}}^{N, L_f} = \{ \bfx \in \mathbf{R}^N : 0 < x_1 < L, x_j < x_{j+1} < x_1 + L_f\}.
\end{equation}
whereas for the Tonks-Girardeau it is simply $\mathcal{D}^{N, L_f}$ which we present as
\begin{equation}
	\mathcal{D}^{N, L_f} = \{ \bfx \in \mathbf{R}^N : 0 < x_1 < L_f, x_j < x_{j+1} < x_1 + L_f\}.
\end{equation}
The two domains differ only in the range of the $x_1$ values. Therefore, translation-invariant observables of the two systems in the parity-symmetric states are identical. In the following we use this observation to determine the overlaps with the BEC state.

\subsection{Overlaps with the BEC state}

We consider now the unnormalized overlaps $\tilde{c}_{\bfl}$ of the projected BEC state with an eigenstate $|\bfl\rangle$ of the hard rods gas. In the wavefunction representation of the overlap, the integration domain can be reduced to the domain~$\mathcal{D}_a^{N, L}$,
\begin{equation}
	\tilde{c}_{\bfl} = (N-1)! \int_{\mathcal{D}_a^{N, L}} {\rm d} \bfr\, \psi(\bfr | \bfl).
\end{equation}
We now perform the hard rods coordinate transformation $\bfx = \bfr - \bfa$. The wavefunction transforms according to~\eqref{psi_TG}, while the integration domain becomes $\bar{\mathcal{D}}_a^{N, L}$,
\begin{equation}
	\tilde{c}_{\bfl} = (N-1)!\int_{\bar{\mathcal{D}}_a^{N, L}} {\rm d} \bfx\, \psi(\bfx | \bfl).
\end{equation}
The wavefunction $\psi(\bfx | \bfl)$ is translationally invariant, therefore, as discussed above, the integration domain can be reduced to $\mathcal{D}^{N, L_f}$ at the cost of multiplying the formula by $L/ L_f$. The remaining integral (together with the factor $(N-1)!$) is then equal to the overlap of the BEC state with an eigenstate of the Tonks-Girardeau gas in a system of length $L_f$. Therefore
\begin{equation}
	\tilde{c}_{\bfl, L} = \frac{L}{L_f} \tilde{c}_{\bfl, L_f}^{\rm TG}.
\end{equation}

Including now the normalization along with the projector $P_a$, cancels exactly the geometric factor since the relation between the norms follows the same rules. This gives $c_{\bfl, L} = c_{\bfl, L_f}^{\rm TG}$ where $c_{\bfl, L_f}^{\rm TG}$ are the overlaps between the BEC state and eigenstates of the Tonks-Girardeau Hamiltonian of $N$ hard-core particles on a periodic line of size $L_f$. The latter are known \cite{DeNardisEtAl2014,Brockmann2014Odd, chen2020exact} which gives
\begin{equation} \label{overlaps}
	c_{\bfl} = \sqrt{N!} \prod_{j=1}^{n} \frac{2}{L_f \lambda_j^+}.
\end{equation}
This is the final expression for the normalized overlaps between the (projected) BEC and the parity-invariant states of the quantum hard rods. In Appendix~\ref{sumrule} we verify that the paired states exhaust the weight of the projected condensate.

\subsection{Quench action and its stationary state}

Some features of the hard rods gas can be explained by the excluded volume effect relating the hard-rods system at length $L$ to hard-core gas of length $L_f$. This holds, for example, for thermal equilibrium properties, where the free energy of the hard-rods gas confined to length $L$ is given by the free energy of the hard-core gas of length $L_f$. The same holds for the quantization conditions which for states of zero momentum $P_{\bfl}$, are those of hard-core particles in the reduced length $L_f$. 

The quench action is formulated in terms of the quasiparticle distribution $\rho_{\rm p}(\lambda)$ with $L\rho_{\rm p}(\lambda) {\rm d}\lambda$ being the number of rapidities in an interval $[\lambda, \lambda + {\rm d}\lambda]$ in a system of length $L$. A related quantity is the so-called {\em total} distribution $\rho_{\rm tot}(\lambda)$, determined through the TBA equations from $\rho_{\rm p}(\lambda)$. In the case of hard-rods the TBA equations can be solved with result
\begin{equation} \label{rho_tot_HR}
    \rho_{\rm tot}(\lambda) = \frac{L_f}{2\pi L}= \frac{1 - \rho_0 a}{2\pi},
\end{equation}
with $\rho_0 = N/L$ being the 1D density. It is the normalization factor of the quasiparticle distribution
\begin{equation}\label{rho_norm}
    \int_{-\infty}^{\infty} {\rm d}\lambda\, \rho_{\rm p}(\lambda) = \rho_0.
\end{equation}
The ratio of the two distributions defines the filling function $n(\lambda) = \rho_{\rm p}(\lambda)/\rho_{\rm tot}(\lambda)$ with the property $0 \leq n(\lambda) \leq 1$. Its normalization is
\begin{equation} \label{norm_filling}
    \int_{-\infty}^{\infty} {\rm d}\lambda\, n(\lambda) = \frac{2\pi \rho_0}{1 - \rho_0 a}.
\end{equation}

The central quantity of the quench action method~\cite{CauxEssler2013,Caux2016} is the functional
\begin{equation} \label{qa_def}
	S[\rho_{\rm p}] = L \left(s^{0}[\rho_{\rm p}] - s^{YY}[\rho_{\rm p}]\right),
\end{equation}
here stated in the canonical ensemble with the density of particles $\rho_0$ fixed. The two terms are the contribution $s^{0}[\rho_{\rm p}]$ from the overlaps and the Yang-Yang entropy density $s^{YY}[\rho_{\rm p}]$. The first one is
\begin{equation}
	s^{0}[\rho_{\rm p}] = - \lim_{\rm th}\frac{2}{L}\text{Re} \ln c_{\bfl}.    
\end{equation} 
Substituting the overlaps~\eqref{overlaps} yields
\begin{equation}
	s^{0}[\rho_{\rm p}] = \int_{0}^{\infty} {\rm d}\lambda \rho_{\rm p}(\lambda) \ln (\lambda^2).
\end{equation}
In writing the formula we have neglected terms that depend on $\rho_{\rm p}$ only through $\rho_0$. Such terms do not influence the saddle point of the quench action $S[\rho_{\rm p}]$ in the canonical picture. 
The second term is 
\begin{equation}
	s^{YY}[\rho_{\rm p}] = - \int_0^{\infty} {\rm d}\lambda \rho_{\rm tot}(\lambda) g(n(\lambda)),
\end{equation}
with $g(n) = n\log n + (1- n)\log (1-n)$. Notice that the range of integration covers only positive rapidities. Negative rapidities are given uniquely by their positive counterparts, hence they don't contribute to entropy.

The quench action is formulated in terms of the quasiparticle density $\rho_{\rm p}(\lambda)$. The effect of the excluded length can be isolated by reformulating the quench action in terms of the filling function $n(\lambda)$. The result is
\begin{equation} \label{qa_hr}
    S[n] = (1 - \rho_0 a)S^{\rm TG}[n],
\end{equation}
where $S^{\rm TG}[n]$ is the quench action for the BEC to the Tonks-Girardeau quench. This relation is a direct consequence of the formula~\eqref{rho_tot_HR} for $\rho_{\rm tot}$ in the gas of hard rods. An immediate consequence of this is that the stationary distributions are equivalent. 
The Tonks-Girardeau action is
\begin{equation}
\label{eq:TG_quench_action}
    \frac{S^{\rm TG}[n]}{L}
    = \frac{1}{2\pi}\int_0^{\infty} {\rm d}\lambda\,
      \bigl[ \ln(\lambda^2)\, n(\lambda) + g\bigl(n(\lambda)\bigr) \bigr],
\end{equation} 
and its saddle point is the Cauchy distribution~\cite{DeNardisEtAl2014} (for a short derivation see Appendix \ref{app:saddle_point_derivation}). Taking into account the normalization~\eqref{norm_filling}, we find
\begin{equation} \label{n_st}
    n^{\rm st}(\lambda) = \frac{1}{1 + (\lambda/\lambda_0)^2}, \quad \lambda_0 = \frac{2\rho_0}{1 - \rho_0 a}
\end{equation}  
The saddle point quasiparticle distribution is obtained after the rescaling $    \rho_{\rm p}^{\rm st}(\lambda) = (1-\rho_0 a)   n^{\rm st}(\lambda)/(2\pi)$ and is also properly normalized \eqref{rho_norm}.

The characteristic feature of the stationary distribution $\rho_{\rm p}^{\rm st}(\lambda)$ are its long tails which render all its moments ill-defined. This can be compared with the thermal state at temperature $1/\beta$, where the distribution takes the usual Fermi-Dirac form
\begin{equation}
	n^{{\rm th}}(\lambda) = \frac{1}{1 + e^{\beta (\lambda^2 - h)}}.
\end{equation}
The effect of the hard rods is hidden in a renormalised chemical potential $h$ and is equivalent to the excluded length~\cite{10.1063/1.1665585}. For the thermal state, the distribution is exponential. Thus, we can expect different features of the observables in the stationary state versus the thermal state. Specifically, we turn now our attention to the correlation functions.

\section{Correlations in the stationary state} \label{sec:corr}
To exhibit the nature of the stationary state, we consider density-density correlations $S(x)$. The exact expression for $S(x)$ in a state of the system characterized by $n(\lambda)$ and for arbitrary values of $0< \rho_0 a< 1$ and $x$ was determined in~\cite{gamayun2026exact}. It reads
\begin{equation}
\label{correlation_function_integral_form}
	S(x) = \sqrt{K} \int_{-\infty}^{\infty} \frac{{\rm d}P}{2\pi} \frac{P^2 e^{-i P x}}{4 \sin^2 (\pi \nu)} \int_{-\infty}^{\infty} {\rm d}s e^{i sP} \mathcal{D}_{\nu} (s),
\end{equation}
where $\sqrt{K} = 1 - \rho_0 a$ and $K$ is the ground-state Luttinger parameter, $\nu = a P /(2\pi)$. $D_{\nu}(s)$ is the Fredholm determinant of a (generalized) sine-kernel,
\begin{equation}\label{DS}
	\mathcal{D}_{\nu}(s) = {\rm det} \left(1 + \left(\xi^2  - 1 \right)  n^{\rm st}(\lambda) \frac{\sin s(\lambda - \mu)/2 }{\pi(\lambda - \mu)}\right),
\end{equation}
where for convenience we introduced $\xi = e^{i \pi \nu}$, and $ n^{\rm st}$ is given in \eqref{n_st}. Alternatively, $S(x)$ can be written as a sum of localised peaks, shifted by integer multiples of the rod length $a$~\cite{gamayun2026exact}:
\begin{equation}
    S(x) = \sqrt{K}\sum_{n=1}^{\lfloor x /a\rfloor} S_n(x-na), 
\end{equation}
where the functions $S_n(x)$ are given by
\begin{equation}
    S_{n}(x) = -\int_{0}^{1} {\rm d}\nu\,
    \frac{e^{-2\pi i \nu n}}{4\sin^{2}(\pi\nu)}\,
    \partial_x^{2} \mathcal{D}_{\nu}(x).
\end{equation}

\begin{figure}
    \includegraphics[width=1\linewidth]{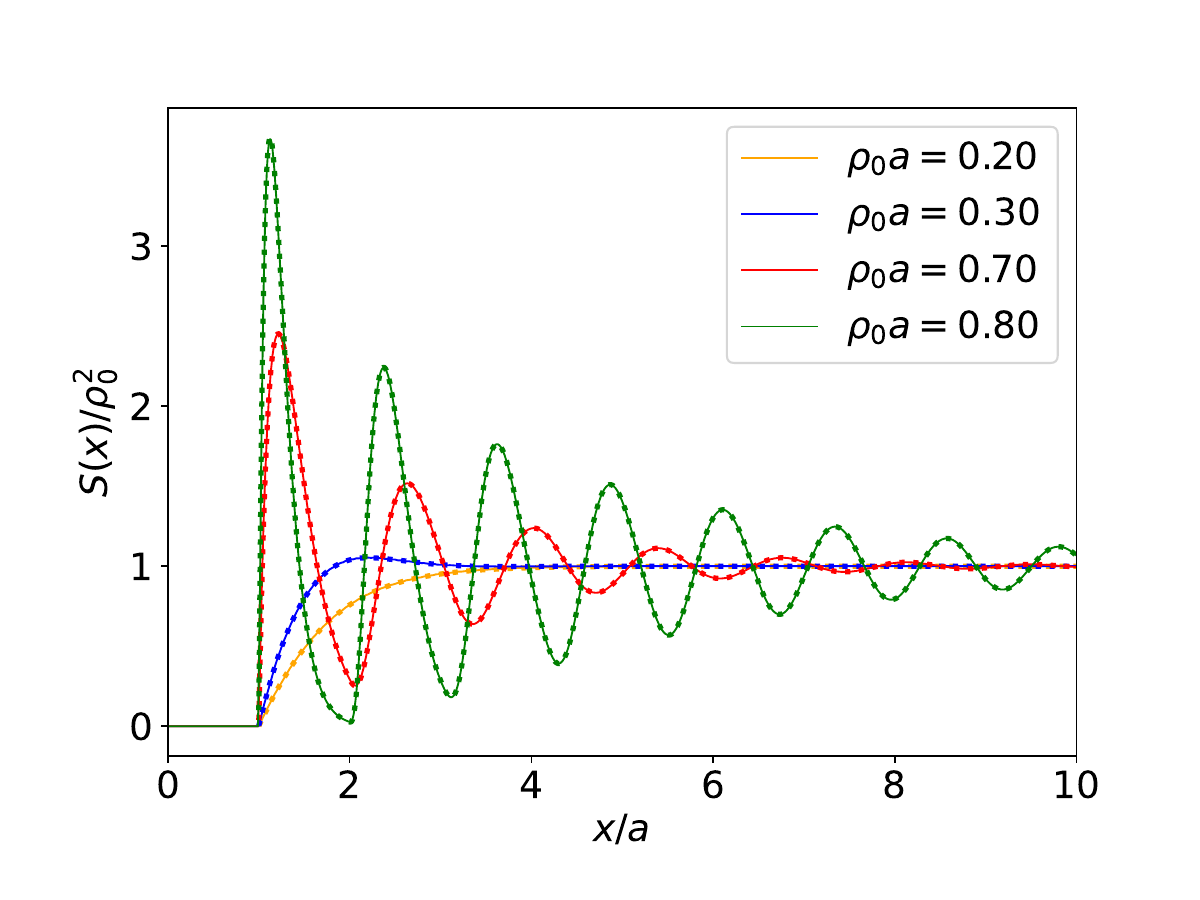}
	\caption{Correlation function $S(x)$ for different $\rho_0 a$: exact result of Eq.~\eqref{correlation_function_integral_form} (solid lines) and its asymptote~\eqref{correlation_function_integral_form_2} (dotted lines). We observe that the asymptotic form is approached essentially immediately, given that the correlator is zero at small distances. For $\rho_0 a = 0.2 < \rho_0 a_c$ we observe exponential decay without oscillations.}
	\label{fig:SSF}
\end{figure}

The Fredholm determinant is amenable to efficient numerical evaluation~\cite{Bornemann2010numerical}. In Fig.~\ref{fig:SSF}  we plot $S(x)$ for representative values of $\rho_0 a$ ranging from weak to strong interactions. For small $\rho_0 a$, the correlation function quickly relaxes to its background value $\rho_0^2$. However, as $\rho_0 a$ approaches 1, pronounced peaks develop, and they grow higher with increasing $\rho_0 a$. This can be read as a form of quasi-crystallisation: near $\rho_0 a \approx 1$ the free space $L_f$ shrinks drastically, and in the close-packing limit $\rho_0 a \to 1$ the particles' relative positions are frozen, so $S(x)$ becomes a comb of evenly spaced Dirac delta peaks.

The structure of individual peaks in the correlation function and the correlation length can be determined from the asymptotic analysis of the Fredholm determinant. In fact, for the Cauchy distribution the asymptotic consists of two contributions (see Appendix \ref{app:asy})
\begin{equation}
\label{eq:Fredholm_asymptotic}
	\mathcal{D}_{\nu}(x) = \cos^2 \left(\frac{\pi \nu}{2} \right) e^{- x \lambda_0 (1 - \xi)} +\sin^2 \left(\frac{\pi \nu}{2} \right) e^{- x \lambda_0 (1 + \xi)},
\end{equation}
where $\lambda_0 = 2\rho_0/\sqrt{K}$ and the formula works for $x>0$. For $x<0$, we use $\mathcal{D}_{\nu}(-x)=\mathcal{D}_{-\nu}(x)$ \cite{gamayun2026exact}. In Appendix~\ref{app:asy} we discuss this in detail.
Once we have the asymptotic form of $\mathcal{D}_\nu(x)$ at our disposal, the determination of the $S_n(x)$ functions is straightforward. We have
\begin{equation}
    S_n(x) =\frac{2\rho_0^{2} e^{-x\lambda_0}}{K}
    \int\limits_{0}^{1}
    e^{-i(2n-1)\pi\nu}
    \sinh\!\left(x\lambda_0 e^{i\pi\nu}\right) {\rm d}\nu .
\end{equation}
Expanding the hyperbolic sine into Taylor series and noticing that all terms except for one vanish when integrated over $\nu$, we arrive at the asymptotic result, 
\begin{equation}
    S_{n}(x) = \frac{2\rho_0^{2} e^{-x\lambda_0}}{K}\,
    \frac{(x\lambda_0)^{2n-1}}{(2n-1)!}, 
\end{equation}
which turns out to have the form of a Poisson distribution.  

For the large-$x$ asymptotics of the full correlation function $S(x)$, the representation~\eqref{correlation_function_integral_form} is better suited. Inserting the asymptotic form~\eqref{eq:Fredholm_asymptotic} into~\eqref{correlation_function_integral_form}, we can evaluate the $s$-integral explicitly, which gives
\begin{align}
S(x) &= \int_{-\infty}^{\infty} \frac{dP}{2\pi}\,
        \frac{\sqrt{K}\,P^{2} e^{-iPx}}{\bigl(2\sin(\pi\nu)\bigr)^{2}}
        \nonumber \\
     &\quad\times \biggl(
        \frac{\cos^{2}(\pi\nu/2)}{\lambda_0\bigl(1-e^{i\pi\nu}\bigr)-iP}
      + \frac{\sin^{2}(\pi\nu/2)}{\lambda_0\bigl(1+e^{i\pi\nu}\bigr)-iP}
        \biggr) \nonumber \\
     &\quad + (x \leftrightarrow -x).
\label{correlation_function_integral_form_2}
\end{align}
The above expression for the correlation function can be evaluated by closing the contour in the complex $P$-plane. For $x>0$ the integrand in the first term diverges in the upper half-plane, hence the contour needs to be closed in the lower half-plane. For the second term ($x\rightarrow-x$) the opposite is true and the contour is chosen in the upper half-plane. By finding the poles and corresponding residues of the integrands in both terms, we can evaluate the integrals via the residue theorem.

The poles are the zeros of the two denominators in \eqref{correlation_function_integral_form_2},
\begin{equation}
\lambda_0\bigl(1-e^{iaP/2}\bigr)-iP = 0, \qquad
\lambda_0\bigl(1+e^{iaP/2}\bigr)-iP = 0.
\end{equation}
By introducing $w = \frac{a}{2}(\lambda_0 -i P)$, these two equations reduce to
\begin{equation}
    w e^w = \pm \frac{a\lambda_0}{2} e^{\frac{a \lambda_0}{2}}. 
\end{equation}
Solutions of these equations are given by the Lambert $W$ function \cite{corless1996lambert}
\begin{equation}
    w_k^{\pm} =  W_k\left( \pm \frac{a \lambda_0}{2} e^{a \lambda_0/2}\right).
\end{equation}
Here $W_k(z)$ is the $k$-th branch of the Lambert function. 

Summing the residues at the poles $P=P_k^{\pm}$ yields the large-$x$ expansion
\begin{equation}
\label{eq:correlation_function_series_form}
	S(x) = \sum_{k =-\infty, \pm}^{\infty} A_k^{\pm} e^{- \xi_k^{\pm} x},
\end{equation}
where
\begin{equation}
    \xi^{\pm}_k = i P_k^{\pm} = \lambda_0 - \frac{2}{a} w_k^{\pm}
\end{equation}
are complex numbers with non-negative real parts. The corresponding residues give the complex amplitudes
\begin{equation}
    A_k^{\pm} = \frac{\rho_0}{a} \frac{w_k^{\pm}}{1+w_k^{\pm}}.
\end{equation}

\begin{figure}
    \centering
    \includegraphics[width=0.95\linewidth]{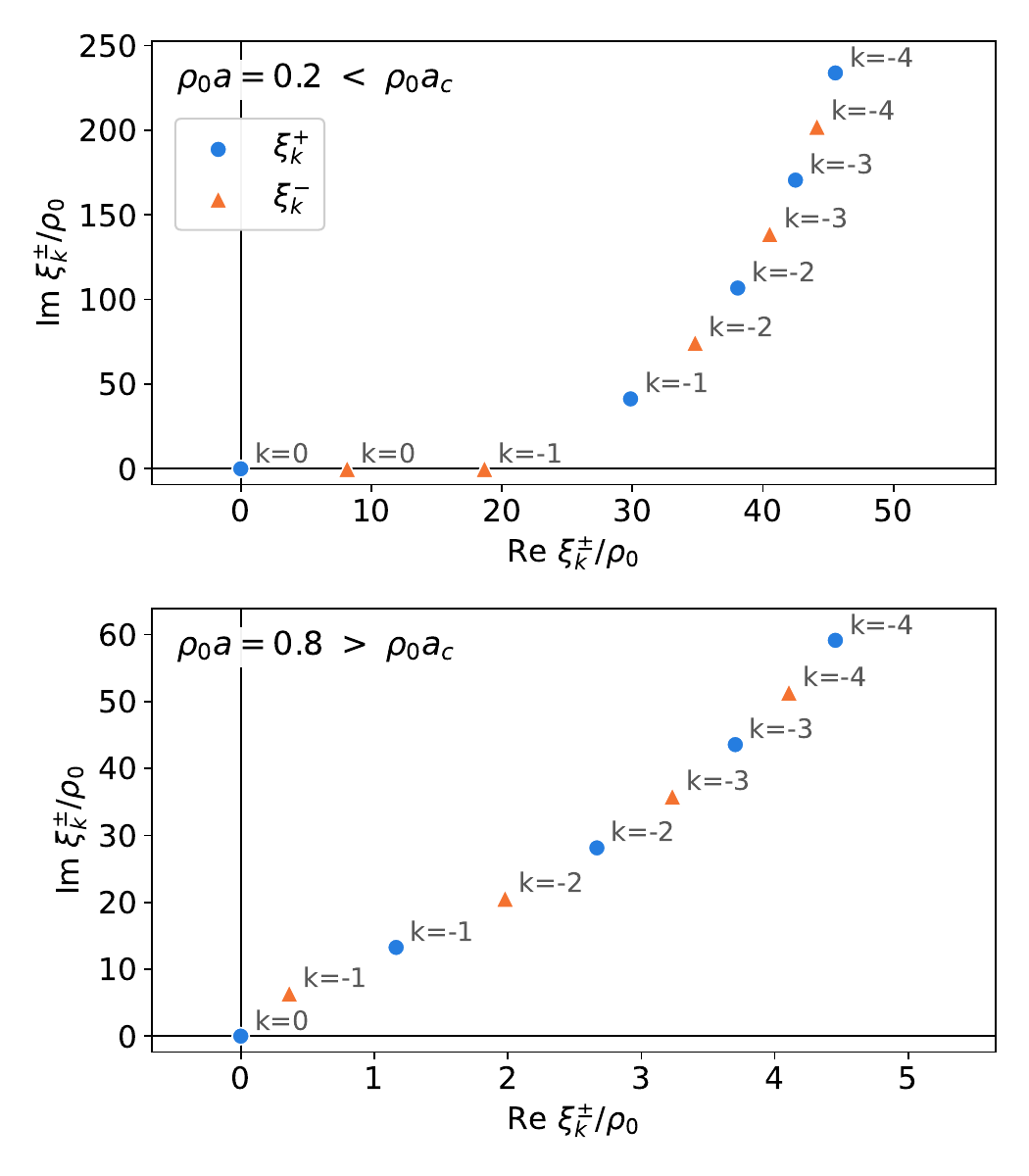}
    \caption{Complex inverse correlation lengths $\xi^{\pm}_k$ in
the non-oscillatory phase (upper plot), $\rho_0 a = 0.2 <\rho_0 a_c$, and in the oscillatory phase (bottom plot), $\rho_0 a = 0.8 >\rho_0 a_c$. Since the set of $\xi^{\pm}_k$ is closed under complex conjugation, we plot only the upper half of the complex plane.}
    \label{fig:xi}
\end{figure}

Values $\xi_k^{\pm}$ for two representative values of $\rho_0a$ are shown in Fig.~\ref{fig:xi}. The leading asymptotic behaviour is controlled by small $k$. Specifically, we find the disconnected term coming from $\xi_0^+ = 0$ and $A_0^+ = \rho_0^2$. The leading connected contribution comes from $\xi_0^-$ and $\xi_{-1}^-$. For $a < a_c$, $\xi_0^-, \xi_{-1}^- \in \mathbb{R}$ and $\xi_0^- < \xi_{-1}^-$. Hence the leading contribution is a pure exponential decay 
\begin{equation}
	S(x) = \rho_0^2 + A_0^- e^{-\xi_0^- x}.
\end{equation}
On the other hand, for $a > a_c$, $\xi_0^-$ and $\xi_{-1}^-$ form a complex-conjugate pair, and the leading term becomes an exponentially damped oscillation, 
\begin{align}
    \nonumber S(x) &= \rho_0 ^2 + 2 \text{Re}\left(A_0^- e^{-\xi_0^- x}\right) \\
    &= \rho_0 ^2 + 2|A_0^-| e^{-\kappa_0^- x} \cos\left(p_0^- x - \arg A_0^-\right), 
\end{align}
where $\kappa_k^{\pm} = \text{Re } \xi_k^{\pm}$ and $ p_k^{\pm} = \text{Im } \xi_k^{\pm}$.

The crossover from monotonic to oscillatory decay occurs at the branch point $z = -1/e$ of the Lambert function, where the two real branches $W_0(z)$ and $W_{-1}(z)$ merge; for $z < -1/e$ they become complex conjugates of each other. The critical value $\rho_0 a_c$ therefore satisfies
\begin{equation}
    \frac{a \lambda_0}{2} e^{a \lambda_0/2} = - 1/e.
\end{equation}
Solving for $\rho_0 a$, using $\lambda_0 = 2\rho_0/(1 - \rho_0 a)$, gives
\begin{equation}
    \rho_0 a_c = \frac{W_0(1/e)}{1+W_0(1/e)} \approx 0.2178.
\end{equation}

Near the branch point $z=-1/e$, the principal branch of the Lambert function
behaves as~\cite{corless1996lambert}
\begin{equation}
    W_0(z) = -1 + \sqrt{2e}\,(z+1/e)^{1/2} + \mathcal{O}(z+1/e).
\end{equation}
The singular part of $\xi^-_0$, with exponent $1/2$, is therefore real for
$z\geq -1/e$ and purely imaginary for $z<-1/e$. Near the critical point this
gives
\begin{equation}
    \kappa^-_0(a)-\kappa^-_0(a_c) \sim
    \begin{cases}
        (a_c-a)^{1/2}, & a<a_c,\\
        a-a_c, & a>a_c,
    \end{cases}
\end{equation}
while $p^-_0(a)=0$ for $a<a_c$ and $p^-_0(a)-p^-_0(a_c)\sim(a-a_c)^{1/2}$ for $a>a_c$.

\begin{figure}
    \centering
    \includegraphics[width=0.95\linewidth]{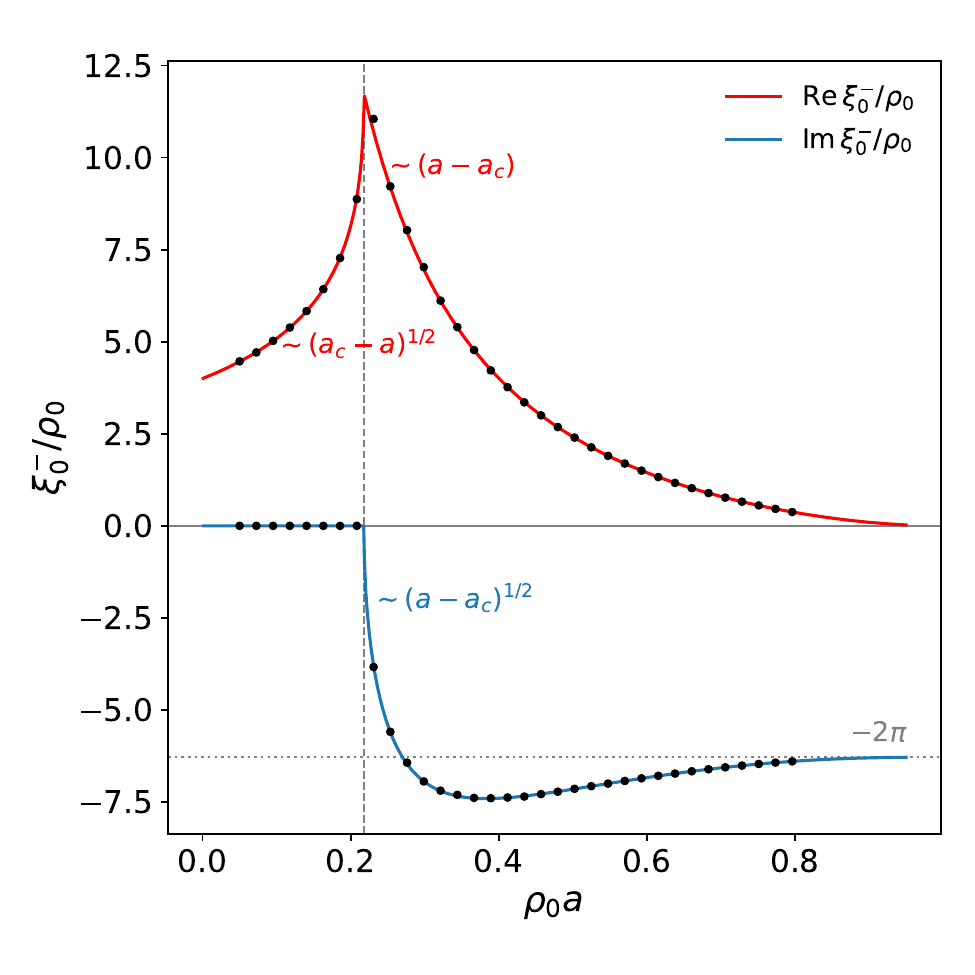}
    \caption{Real and imaginary parts of $\xi_0^{-}/\rho_0$ versus $\rho_0 a$. Below
$\rho_0 a_c$ (dashed line) $\mathrm{Im}\,\xi_0^{-}=0$ and the tail of $S(x)$ does
not oscillate; above it, $\mathrm{Im}\,\xi_0^{-}\neq 0$ and oscillations appear.
$\mathrm{Re}\,\xi_0^{-}$ peaks at $\rho_0 a_c$, where the correlation length is
shortest. Labels give the leading behaviour on either side of $\rho_0 a_c$.
Black dots: GPOF fits to numerical data.}
    \label{fig:xi_vs_a}
\end{figure}

The behaviour of real and imaginary parts of $\xi_0^-$ as a function of interaction strength $\rho_0 a$ is shown in Fig.~\ref{fig:xi_vs_a}. The separation between the two phases, non-oscillatory ($a<a_c$) and oscillatory ($a>a_c$) is clearly visible. Additionally, we find that the correlation length is minimal exactly at $\rho_0 a = \rho_0 a_c$. The analytical asymptotic results are further compared with numerical results. These were obtained by computing $S(x)$ numerically and fitting it to the exponential expression of the form \eqref{eq:correlation_function_series_form} via the generalised pencil-of-function method (GPOF)~\cite{sarkar1995using}. We find good agreement of asymptotic results with numerics. 

The two regimes can be understood as the outcome of two competing mechanisms. For $\rho_0 a \ll 1$, increasing $\rho_0 a$ injects more energy into the system through the quench, which shortens the correlation length. Near close packing, $\rho_0 a \to 1$, geometric constraints instead enhance correlations, producing sharp peaks and a diverging correlation length. Interaction-induced decorrelation and geometric ordering dominate at opposite ends, and as it turns out the crossover between them is sharp: it occurs exactly at $\rho_0 a = \rho_0 a_c$, where Friedel-like oscillations appear. Following the nomenclature from the soft matter studies of ionic solutions~\cite{LeoteDeCarvalhoEvans1994,10.1063/5.0238708} this is a Kirkwood crossover separating monotonic decay from the damped oscillations of the correlator. Interestingly, in such completely different physical situations it can appear also through the excluded volume effect~\cite{PhysRevE.100.042615}.

Interestingly, the coarse-grained observables, such like the density-density susceptibility
\begin{equation}
    C = \int {\rm d}x \left[S(x) - \rho_0^2 \right],
\end{equation}
does not signal the existence of the crossover. Indeed, for the quantum hard rod gas~\cite{gamayun2026exact}
\begin{equation}
    C = (1 - \rho_0 a)^3 \int \frac{{\rm d}\lambda}{2\pi} n(\lambda) (1 - n(\lambda))
\end{equation}
which in the stationary state evaluates to $C_{\rm st} = \pi \rho_0 K$
and is a smooth function of $\rho_0 a$ across the critical point.

\section{Conclusions}

In this work we have considered the quench turning on the hard-rod interactions in the one-dimensional Bose gas. We have determined the exact microscopic overlaps between the initial BEC state and the eigenstate of the hard-rod gas. The overlaps were then fed into the quench action to determine the stationary state. This approach gives a non-perturbative characterization of the stationary state covering both the weakly interacting regime $\rho_0a \approx 0$ and strongly interacting $\rho_0 a \lesssim 1$. Interestingly, the change of the interacting parameter affects only the width of the quasiparticle stationary distribution keeping it always of the Cauchy form. Furthermore, both the overlaps and the quench action can be explained through the excluded length effect of the Tonks-Girardeau gas. 

Afterwards, we have turned our attention to the correlations thereof. Here instead, we have found that the density-density correlation functions depend strongly on $\rho_0 a$. In the asymptotic regime, they are characterized by a monotonic exponential decay in the weakly interacting regime of $\rho_0a < \rho_0 a_c$ which changes into a strongly oscillatory one for strong interactions at larger packing parameter. Interestingly, the crossover point is characterized by the shortest correlation length. The correlation length has a cusp at the crossover point and is characterized by exponents $1/2$ from below and $1$ from above.

We have also observed that while the existence of two different phases is apparent in the density-density correlation functions, other, more coarse-grained measures do not witness it. We have exemplified this with the density-density susceptibility -- a thermodynamic quantity easily obtainable from the correlation function itself. 

Our work shows that even in a simple hard rod gas the non-equilibrium states of quantum matter are rich and can exhibit structural crossovers. Their classification and understanding remains an open problem related to the analysis of the Fredholm determinants and associated Riemann-Hilbert problems.  Understanding of the dynamics itself, not only of the stationary state, is another open problem, so far solved only for the hard-core particles~\cite{DeNardis_2014,PhysRevA.97.033609}. 

\begin{acknowledgments}
We acknowledge inspiring discussions with Jean-S\'ebastien Caux, Jacopo De Nardis, Lorenzo Piroli and Marcin P. Pruszczyk. 
W.K and M.P. acknowledge support from the National
Science Centre, Poland, under the OPUS grant
2022/47/B/ST2/03334. O.G. acknowledges support from Cognia AI. 



\end{acknowledgments}

\vspace{0.25cm}

\begin{appendix}

\section{Sum rule for the overlaps}
\label{sumrule}
We verify that the overlaps $\bar{c}_\bfl$ obey the sum rule~\eqref{sum_rule}. Starting with the even $N$ case we observe that \begin{equation}
	\sum_{\bfl} |\bar{c}_\bfl|^2 = N! \left(\frac{L_f}{L}\right)^{N-1} \sum_{\bfn} \prod_{j=1}^n \frac{1}{\pi^2 (n_j+1/2)^2} = \left(\frac{L_f}{L}\right)^{N-1}.
\end{equation}
The sum here is over all possible sets of strictly ordered and positive integers: $0 \leq n_1 < n_2 < \dots < n_n$ with $n = N/2$.
We have used
\begin{equation} \label{sum_even}
	\sum_{\bfn} \prod_{j=1}^n \frac{1}{\pi^2 (n_j+1/2)^2} = \frac{1}{N!}.
\end{equation}
For $N$ odd we are led to consider a similar sum
\begin{equation} \label{sum_odd}
	\sum_{\bfn} \prod_{j=1}^n \frac{1}{\pi^2 n_j^2} = \frac{1}{N!},
\end{equation}
with now $n = (N-1)/2$. 

Let us briefly derive Eqs.~\eqref{sum_even} and~\eqref{sum_odd}. We introduce the generating functions
\begin{align}
    g_{\rm even}(y) &= \prod_{m=0}^{\infty}\left(1+\frac{y}{\pi^2(m+1/2)^2}\right), \\
    g_{\rm odd}(y) &= \prod_{m=1}^{\infty}\left(1+\frac{y}{\pi^2 m^2}\right).
\end{align}
Expanding the products in powers of $y$, one sees that the left-hand sides of~\eqref{sum_even} and~\eqref{sum_odd} are precisely the coefficients of $y^n$ in $g_{\rm even}(y)$ and $g_{\rm odd}(y)$, respectively. On the other hand, Euler's infinite-product formulas for the cosine and sine,
\begin{equation}
    \cos(\pi x) = \prod_{m=0}^{\infty}\left(1-\frac{x^2}{(m+1/2)^2}\right),
\end{equation}
\begin{equation}
    \sin(\pi x) = \pi x\prod_{m=1}^{\infty}\left(1-\frac{x^2}{m^2}\right),
\end{equation}
evaluated at $x = i\sqrt{y}/\pi$, give closed forms for the generating functions,
\begin{align}
    g_{\rm even}(y) &= \cosh\sqrt{y} = \sum_{k=0}^\infty \frac{y^k}{(2k)!}, \\
    g_{\rm odd}(y) &= \frac{\sinh\sqrt{y}}{\sqrt{y}} = \sum_{k=0}^\infty \frac{y^k}{(2k+1)!}.
\end{align}
Reading off the coefficient of $y^n$ gives $1/(2n)! = 1/N!$ for even $N$ and $1/(2n+1)! = 1/N!$ for odd $N$, which proves~\eqref{sum_even} and~\eqref{sum_odd}.

\section{Saddle point of the quench action}
\label{app:saddle_point_derivation}

Varying the quench action~\eqref{eq:TG_quench_action} under the constraint
$\int_0^{\infty} d\lambda\, n(\lambda) = \pi\rho_0/(1-\rho_0 a)$
gives
\begin{equation}
    \frac{\delta S^{\text{TG}}}{L} = \int_0^{\infty} d\lambda\,
    \left[\ln \lambda^2 + \ln\frac{n(\lambda)}{1-n(\lambda)}\right] \delta n(\lambda).
\end{equation}
Because of the normalisation constraint, the variation satisfies
$\int_0^{\infty} d\lambda\,\delta n(\lambda) = 0$. The saddle point therefore
only requires the integrand to be constant, not zero. Writing this constant
as $\ln \lambda_0^2$, we obtain
\begin{equation}
    \ln \frac{\lambda^2}{\lambda_0^2} + \ln\frac{n(\lambda)}{1-n(\lambda)} = 0.
\end{equation}
Solving for $n(\lambda)$ and fixing $\lambda_0$ by normalisation yields the
stationary distribution~\eqref{n_st}.

\section{Asymptotics of the Fredholm determinant} \label{app:asy}

The large-$x$ behaviour of the determinant can be obtained using Slavnov's formula for Fredholm determinants acting on the real axis \cite{Slavnov2010,GamayunZhuralev}. Specifically, consider
\begin{equation}
    T_x = \det \left(1+\frac{\theta(q)}{2\pi i } \frac{e^{i(q-p)x/2} -e^{i(p-q)x/2} }{q-p} \right)
\end{equation}
where the operator acts on $L_2(\mathbb{R})$ and $\theta(q)$ is a smooth function. The determinant admits the exact representation
\begin{equation}
    T_x =  \det(1 + \hat{K}) e^{\Phi(x)},
\end{equation}
where 
    \begin{equation}
  \Phi(x)= -ix \int\limits_{-\infty}^\infty q d\eta(q)   + \iint\limits_{-\infty}^\infty  \ln(k-q) d\eta(k) d\eta(q).
\end{equation}
Here $\eta(k)=\ln(1+\theta(k))/2\pi i$, and the kernel is
\begin{equation}
    K(k_1,k_2) = \frac{e^{ik_1 x+ 2\Omega_{\more}(k_1)}\theta(k_1)}{2\pi i(1+\theta(k_1))} \frac{b_{\more}(k_1)-b_{\more}(k_2)}{k_1-k_2}.
\end{equation}
The auxiliary function $b_{\more}(k)$ is defined by
\begin{equation}
    b_{\more}(q) = - \int\limits_{-\infty}^\infty \frac{dk}{2\pi i} \frac{\theta(k) e^{-ikx-2\Omega_{\scaleto{<}{3pt}}(k)}}{(1+\theta(k))(k-q-i0)}.
\end{equation}
The Cauchy transforms of $\eta(s)$ are
\begin{equation}
    \Omega_{\less}(k) = \int\limits_{-\infty}^\infty \frac{\eta(s) ds}{s-k+i0},\qquad    \Omega_{\more}(k) = \int\limits_{-\infty}^\infty \frac{\eta(s) ds}{s-k-i0}.
\end{equation}
For a generic meromorphic function $\theta(q)$, the factor $e^{\Phi(x)}$ gives the leading asymptotic behaviour, while the Fredholm expansion of $\det(1+\hat{K})$ generates the subleading terms. These can be expressed as a sum of contributions associated with the zeros $s^{\pm}_k$ of $1+\theta(k)$ in the upper and lower half-planes, respectively.
For the determinant~\eqref{DS}, we have $1+\theta(k) = (k^2+\gamma^2)/(k^2+\lambda_0^2)$ with $\gamma= \lambda_0 e^{\pi i \nu}$. There is therefore only one pair of zeros, $s^\pm = \pm i \gamma$, and the determinant simplifies to
\begin{equation}
    \det(1+\hat{K}) = 1 + 
    \frac{
      e^{ix(z-w)}
      e^{2\Omega_{\more}(z)}
      e^{-2\Omega_{\less}(w)}
    }{
      \theta'(z)\theta'(w)(z-w)^2
    }\Big|_{\substack{z=s^+ \\ w=s^-}}.
\end{equation}
We also obtain explicit expressions for the Cauchy factors associated with $\Omega$:
\begin{equation}
    e^{\Omega_>(k)}
    =\frac{k+i\gamma}{k+i\lambda_0},
    \qquad
    e^{-\Omega_<(k)}
    =\frac{k-i\gamma}{k-i\lambda_0},
    \label{eq:cauchy-proof-factors}
\end{equation}
Substituting these expressions gives
\begin{equation}
        \det(1+\hat{K}) = 1 - \left(\frac{e^{\pi i \nu}-1}{e^{\pi i \nu}+1}\right)^2 e^{-2x e^{\pi i \nu}\lambda_0}.
\end{equation}

It remains to evaluate $\Phi(x)$. The single integral gives
\begin{equation}
    \int q d\eta(q) =   \int \frac{i q^2 \left(\gamma ^2-\lambda _0^2\right)dq}{\pi  \left(\gamma ^2+q^2\right) \left(\lambda _0^2+q^2\right)} = i\lambda_0 (e^{\pi i \nu }-1)
\end{equation}
For the double integral, we first shift the integration variable $k\to k+q$ and then integrate over $q$:
\begin{equation}
\begin{aligned}
   &I_2 \equiv  \iint\limits_{-\infty}^\infty  \ln(k-q) d\eta(k) d\eta(q) = \\ &\iint\limits_{-\infty}^\infty  \ln(k) d\eta(k+q) d\eta(q)  =  \\     
   &\int\limits_{-\infty}^\infty  \frac{dk}{\pi} \left(
    \frac{2(\gamma+\lambda_0)\ln(k) }{k^2 +(\gamma+\lambda_0)^2}-\frac{2\gamma\ln(k) }{k^2 + 4\gamma^2} - \frac{2\lambda_0\ln(k) }{k^2 + 4 \lambda_0^2} 
    \right).
\end{aligned}
\end{equation}
A formal rescaling of the remaining integration variable yields $I_2  = \ln \cos^2\frac{\pi \nu}{2}$. Combining these results, we recover Eq.~\eqref{eq:Fredholm_asymptotic}.

\end{appendix}

\bibliographystyle{apsrev4-2}
\bibliography{literatura}

\begin{thebibliography}{35}%
\makeatletter
\providecommand \@ifxundefined [1]{%
 \@ifx{#1\undefined}
}%
\providecommand \@ifnum [1]{%
 \ifnum #1\expandafter \@firstoftwo
 \else \expandafter \@secondoftwo
 \fi
}%
\providecommand \@ifx [1]{%
 \ifx #1\expandafter \@firstoftwo
 \else \expandafter \@secondoftwo
 \fi
}%
\providecommand \natexlab [1]{#1}%
\providecommand \enquote  [1]{``#1''}%
\providecommand \bibnamefont  [1]{#1}%
\providecommand \bibfnamefont [1]{#1}%
\providecommand \citenamefont [1]{#1}%
\providecommand \href@noop [0]{\@secondoftwo}%
\providecommand \href [0]{\begingroup \@sanitize@url \@href}%
\providecommand \@href[1]{\@@startlink{#1}\@@href}%
\providecommand \@@href[1]{\endgroup#1\@@endlink}%
\providecommand \@sanitize@url [0]{\catcode `\\12\catcode `\$12\catcode
  `\&12\catcode `\#12\catcode `\^12\catcode `\_12\catcode `\%12\relax}%
\providecommand \@@startlink[1]{}%
\providecommand \@@endlink[0]{}%
\providecommand \url  [0]{\begingroup\@sanitize@url \@url }%
\providecommand \@url [1]{\endgroup\@href {#1}{\urlprefix }}%
\providecommand \urlprefix  [0]{URL }%
\providecommand \Eprint [0]{\href }%
\providecommand \doibase [0]{https://doi.org/}%
\providecommand \selectlanguage [0]{\@gobble}%
\providecommand \bibinfo  [0]{\@secondoftwo}%
\providecommand \bibfield  [0]{\@secondoftwo}%
\providecommand \translation [1]{[#1]}%
\providecommand \BibitemOpen [0]{}%
\providecommand \bibitemStop [0]{}%
\providecommand \bibitemNoStop [0]{.\EOS\space}%
\providecommand \EOS [0]{\spacefactor3000\relax}%
\providecommand \BibitemShut  [1]{\csname bibitem#1\endcsname}%
\let\auto@bib@innerbib\@empty
\bibitem [{\citenamefont {D'Alessio}\ \emph {et~al.}(2016)\citenamefont
  {D'Alessio}, \citenamefont {Kafri}, \citenamefont {Polkovnikov},\ and\
  \citenamefont {Rigol}}]{DAlessioEtAl2016}%
  \BibitemOpen
  \bibfield  {author} {\bibinfo {author} {\bibfnamefont {L.}~\bibnamefont
  {D'Alessio}}, \bibinfo {author} {\bibfnamefont {Y.}~\bibnamefont {Kafri}},
  \bibinfo {author} {\bibfnamefont {A.}~\bibnamefont {Polkovnikov}},\ and\
  \bibinfo {author} {\bibfnamefont {M.}~\bibnamefont {Rigol}},\ }\href
  {https://doi.org/10.1080/00018732.2016.1198134} {\bibfield  {journal}
  {\bibinfo  {journal} {Advances in Physics}\ }\textbf {\bibinfo {volume}
  {65}},\ \bibinfo {pages} {239} (\bibinfo {year} {2016})}\BibitemShut
  {NoStop}%
\bibitem [{\citenamefont {Calabrese}\ and\ \citenamefont
  {Cardy}(2016)}]{CalabreseCardy2016}%
  \BibitemOpen
  \bibfield  {author} {\bibinfo {author} {\bibfnamefont {P.}~\bibnamefont
  {Calabrese}}\ and\ \bibinfo {author} {\bibfnamefont {J.}~\bibnamefont
  {Cardy}},\ }\href {https://doi.org/10.1088/1742-5468/2016/06/064003}
  {\bibfield  {journal} {\bibinfo  {journal} {J. Stat. Mech.}\ }\textbf
  {\bibinfo {volume} {2016}},\ \bibinfo {pages} {064003} (\bibinfo {year}
  {2016})}\BibitemShut {NoStop}%
\bibitem [{\citenamefont {Nahum}\ \emph {et~al.}(2017)\citenamefont {Nahum},
  \citenamefont {Ruhman}, \citenamefont {Vijay},\ and\ \citenamefont
  {Haah}}]{NahumEtAl2017}%
  \BibitemOpen
  \bibfield  {author} {\bibinfo {author} {\bibfnamefont {A.}~\bibnamefont
  {Nahum}}, \bibinfo {author} {\bibfnamefont {J.}~\bibnamefont {Ruhman}},
  \bibinfo {author} {\bibfnamefont {S.}~\bibnamefont {Vijay}},\ and\ \bibinfo
  {author} {\bibfnamefont {J.}~\bibnamefont {Haah}},\ }\href
  {https://doi.org/10.1103/PhysRevX.7.031016} {\bibfield  {journal} {\bibinfo
  {journal} {Phys. Rev. X}\ }\textbf {\bibinfo {volume} {7}},\ \bibinfo {pages}
  {031016} (\bibinfo {year} {2017})}\BibitemShut {NoStop}%
\bibitem [{\citenamefont {Vidal}(2004)}]{Vidal2004}%
  \BibitemOpen
  \bibfield  {author} {\bibinfo {author} {\bibfnamefont {G.}~\bibnamefont
  {Vidal}},\ }\href {https://doi.org/10.1103/PhysRevLett.93.040502} {\bibfield
  {journal} {\bibinfo  {journal} {Phys. Rev. Lett.}\ }\textbf {\bibinfo
  {volume} {93}},\ \bibinfo {pages} {040502} (\bibinfo {year}
  {2004})}\BibitemShut {NoStop}%
\bibitem [{\citenamefont {Kinoshita}\ \emph {et~al.}(2006)\citenamefont
  {Kinoshita}, \citenamefont {Wenger},\ and\ \citenamefont
  {Weiss}}]{KinoshitaWengerWeiss2006}%
  \BibitemOpen
  \bibfield  {author} {\bibinfo {author} {\bibfnamefont {T.}~\bibnamefont
  {Kinoshita}}, \bibinfo {author} {\bibfnamefont {T.}~\bibnamefont {Wenger}},\
  and\ \bibinfo {author} {\bibfnamefont {D.~S.}\ \bibnamefont {Weiss}},\ }\href
  {https://doi.org/10.1038/nature04693} {\bibfield  {journal} {\bibinfo
  {journal} {Nature}\ }\textbf {\bibinfo {volume} {440}},\ \bibinfo {pages}
  {900} (\bibinfo {year} {2006})}\BibitemShut {NoStop}%
\bibitem [{\citenamefont {Rigol}\ \emph {et~al.}(2007)\citenamefont {Rigol},
  \citenamefont {Dunjko}, \citenamefont {Yurovsky},\ and\ \citenamefont
  {Olshanii}}]{RigolEtAl2007}%
  \BibitemOpen
  \bibfield  {author} {\bibinfo {author} {\bibfnamefont {M.}~\bibnamefont
  {Rigol}}, \bibinfo {author} {\bibfnamefont {V.}~\bibnamefont {Dunjko}},
  \bibinfo {author} {\bibfnamefont {V.}~\bibnamefont {Yurovsky}},\ and\
  \bibinfo {author} {\bibfnamefont {M.}~\bibnamefont {Olshanii}},\ }\href
  {https://doi.org/10.1103/PhysRevLett.98.050405} {\bibfield  {journal}
  {\bibinfo  {journal} {Phys. Rev. Lett.}\ }\textbf {\bibinfo {volume} {98}},\
  \bibinfo {pages} {050405} (\bibinfo {year} {2007})}\BibitemShut {NoStop}%
\bibitem [{\citenamefont {Castro-Alvaredo}\ \emph {et~al.}(2016)\citenamefont
  {Castro-Alvaredo}, \citenamefont {Doyon},\ and\ \citenamefont
  {Yoshimura}}]{CastroAlvaredoDoyonYoshimura2016}%
  \BibitemOpen
  \bibfield  {author} {\bibinfo {author} {\bibfnamefont {O.~A.}\ \bibnamefont
  {Castro-Alvaredo}}, \bibinfo {author} {\bibfnamefont {B.}~\bibnamefont
  {Doyon}},\ and\ \bibinfo {author} {\bibfnamefont {T.}~\bibnamefont
  {Yoshimura}},\ }\href {https://doi.org/10.1103/PhysRevX.6.041065} {\bibfield
  {journal} {\bibinfo  {journal} {Phys. Rev. X}\ }\textbf {\bibinfo {volume}
  {6}},\ \bibinfo {pages} {041065} (\bibinfo {year} {2016})}\BibitemShut
  {NoStop}%
\bibitem [{\citenamefont {Bertini}\ \emph {et~al.}(2016)\citenamefont
  {Bertini}, \citenamefont {Collura}, \citenamefont {De~Nardis},\ and\
  \citenamefont {Fagotti}}]{BertiniEtAl2016}%
  \BibitemOpen
  \bibfield  {author} {\bibinfo {author} {\bibfnamefont {B.}~\bibnamefont
  {Bertini}}, \bibinfo {author} {\bibfnamefont {M.}~\bibnamefont {Collura}},
  \bibinfo {author} {\bibfnamefont {J.}~\bibnamefont {De~Nardis}},\ and\
  \bibinfo {author} {\bibfnamefont {M.}~\bibnamefont {Fagotti}},\ }\href
  {https://doi.org/10.1103/PhysRevLett.117.207201} {\bibfield  {journal}
  {\bibinfo  {journal} {Phys. Rev. Lett.}\ }\textbf {\bibinfo {volume} {117}},\
  \bibinfo {pages} {207201} (\bibinfo {year} {2016})}\BibitemShut {NoStop}%
\bibitem [{\citenamefont {Caux}\ and\ \citenamefont
  {Essler}(2013)}]{CauxEssler2013}%
  \BibitemOpen
  \bibfield  {author} {\bibinfo {author} {\bibfnamefont {J.-S.}\ \bibnamefont
  {Caux}}\ and\ \bibinfo {author} {\bibfnamefont {F.~H.~L.}\ \bibnamefont
  {Essler}},\ }\href {https://doi.org/10.1103/PhysRevLett.110.257203}
  {\bibfield  {journal} {\bibinfo  {journal} {Phys. Rev. Lett.}\ }\textbf
  {\bibinfo {volume} {110}},\ \bibinfo {pages} {257203} (\bibinfo {year}
  {2013})},\ \Eprint {https://arxiv.org/abs/1301.3806} {arXiv:1301.3806
  [cond-mat.str-el]} \BibitemShut {NoStop}%
\bibitem [{\citenamefont {Caux}(2016)}]{Caux2016}%
  \BibitemOpen
  \bibfield  {author} {\bibinfo {author} {\bibfnamefont {J.-S.}\ \bibnamefont
  {Caux}},\ }\href {https://doi.org/10.1088/1742-5468/2016/06/064006}
  {\bibfield  {journal} {\bibinfo  {journal} {J. Stat. Mech.}\ }\textbf
  {\bibinfo {volume} {2016}},\ \bibinfo {pages} {064006} (\bibinfo {year}
  {2016})}\BibitemShut {NoStop}%
\bibitem [{\citenamefont {Wouters}\ \emph {et~al.}(2014)\citenamefont
  {Wouters}, \citenamefont {De~Nardis}, \citenamefont {Brockmann},
  \citenamefont {Fioretto}, \citenamefont {Rigol},\ and\ \citenamefont
  {Caux}}]{WoutersEtAl2014}%
  \BibitemOpen
  \bibfield  {author} {\bibinfo {author} {\bibfnamefont {B.}~\bibnamefont
  {Wouters}}, \bibinfo {author} {\bibfnamefont {J.}~\bibnamefont {De~Nardis}},
  \bibinfo {author} {\bibfnamefont {M.}~\bibnamefont {Brockmann}}, \bibinfo
  {author} {\bibfnamefont {D.}~\bibnamefont {Fioretto}}, \bibinfo {author}
  {\bibfnamefont {M.}~\bibnamefont {Rigol}},\ and\ \bibinfo {author}
  {\bibfnamefont {J.-S.}\ \bibnamefont {Caux}},\ }\href
  {https://doi.org/10.1103/PhysRevLett.113.117202} {\bibfield  {journal}
  {\bibinfo  {journal} {Phys. Rev. Lett.}\ }\textbf {\bibinfo {volume} {113}},\
  \bibinfo {pages} {117202} (\bibinfo {year} {2014})}\BibitemShut {NoStop}%
\bibitem [{\citenamefont {De~Nardis}\ \emph {et~al.}(2014)\citenamefont
  {De~Nardis}, \citenamefont {Wouters}, \citenamefont {Brockmann},\ and\
  \citenamefont {Caux}}]{DeNardisEtAl2014}%
  \BibitemOpen
  \bibfield  {author} {\bibinfo {author} {\bibfnamefont {J.}~\bibnamefont
  {De~Nardis}}, \bibinfo {author} {\bibfnamefont {B.}~\bibnamefont {Wouters}},
  \bibinfo {author} {\bibfnamefont {M.}~\bibnamefont {Brockmann}},\ and\
  \bibinfo {author} {\bibfnamefont {J.-S.}\ \bibnamefont {Caux}},\ }\href
  {https://doi.org/10.1103/PhysRevA.89.033601} {\bibfield  {journal} {\bibinfo
  {journal} {Phys. Rev. A}\ }\textbf {\bibinfo {volume} {89}},\ \bibinfo
  {pages} {033601} (\bibinfo {year} {2014})}\BibitemShut {NoStop}%
\bibitem [{\citenamefont {Tonks}(1936)}]{Tonks1936}%
  \BibitemOpen
  \bibfield  {author} {\bibinfo {author} {\bibfnamefont {L.}~\bibnamefont
  {Tonks}},\ }\href {https://doi.org/10.1103/PhysRev.50.955} {\bibfield
  {journal} {\bibinfo  {journal} {Phys. Rev.}\ }\textbf {\bibinfo {volume}
  {50}},\ \bibinfo {pages} {955} (\bibinfo {year} {1936})}\BibitemShut
  {NoStop}%
\bibitem [{\citenamefont {Mazzanti}\ \emph {et~al.}(2008)\citenamefont
  {Mazzanti}, \citenamefont {Astrakharchik}, \citenamefont {Boronat},\ and\
  \citenamefont {Casulleras}}]{MazzantiEtAl2008}%
  \BibitemOpen
  \bibfield  {author} {\bibinfo {author} {\bibfnamefont {F.}~\bibnamefont
  {Mazzanti}}, \bibinfo {author} {\bibfnamefont {G.~E.}\ \bibnamefont
  {Astrakharchik}}, \bibinfo {author} {\bibfnamefont {J.}~\bibnamefont
  {Boronat}},\ and\ \bibinfo {author} {\bibfnamefont {J.}~\bibnamefont
  {Casulleras}},\ }\href {https://doi.org/10.1103/PhysRevLett.100.020401}
  {\bibfield  {journal} {\bibinfo  {journal} {Phys. Rev. Lett.}\ }\textbf
  {\bibinfo {volume} {100}},\ \bibinfo {pages} {020401} (\bibinfo {year}
  {2008})}\BibitemShut {NoStop}%
\bibitem [{\citenamefont {Motta}\ \emph {et~al.}(2016)\citenamefont {Motta},
  \citenamefont {Vitali}, \citenamefont {Rossi}, \citenamefont {Galli},\ and\
  \citenamefont {Bertaina}}]{MottaEtAl2016}%
  \BibitemOpen
  \bibfield  {author} {\bibinfo {author} {\bibfnamefont {M.}~\bibnamefont
  {Motta}}, \bibinfo {author} {\bibfnamefont {E.}~\bibnamefont {Vitali}},
  \bibinfo {author} {\bibfnamefont {M.}~\bibnamefont {Rossi}}, \bibinfo
  {author} {\bibfnamefont {D.~E.}\ \bibnamefont {Galli}},\ and\ \bibinfo
  {author} {\bibfnamefont {G.}~\bibnamefont {Bertaina}},\ }\href
  {https://doi.org/10.1103/PhysRevA.94.043627} {\bibfield  {journal} {\bibinfo
  {journal} {Phys. Rev. A}\ }\textbf {\bibinfo {volume} {94}},\ \bibinfo
  {pages} {043627} (\bibinfo {year} {2016})}\BibitemShut {NoStop}%
\bibitem [{\citenamefont {Kiedrzy{\'n}ski}\ \emph {et~al.}(2026)\citenamefont
  {Kiedrzy{\'n}ski}, \citenamefont {Witkowska},\ and\ \citenamefont
  {Panfil}}]{KiedrzynskiWitkowskaPanfil2026}%
  \BibitemOpen
  \bibfield  {author} {\bibinfo {author} {\bibfnamefont {S.}~\bibnamefont
  {Kiedrzy{\'n}ski}}, \bibinfo {author} {\bibfnamefont {E.}~\bibnamefont
  {Witkowska}},\ and\ \bibinfo {author} {\bibfnamefont {M.}~\bibnamefont
  {Panfil}},\ }\href {https://doi.org/10.1103/7s4y-hwtv} {\bibfield  {journal}
  {\bibinfo  {journal} {Phys. Rev. B}\ }\textbf {\bibinfo {volume} {113}},\
  \bibinfo {pages} {045401} (\bibinfo {year} {2026})},\ \Eprint
  {https://arxiv.org/abs/2509.02314} {arXiv:2509.02314} \BibitemShut {NoStop}%
\bibitem [{\citenamefont {Gamayun}\ and\ \citenamefont
  {Panfil}(2026)}]{gamayun2026exact}%
  \BibitemOpen
  \bibfield  {author} {\bibinfo {author} {\bibfnamefont {O.}~\bibnamefont
  {Gamayun}}\ and\ \bibinfo {author} {\bibfnamefont {M.}~\bibnamefont
  {Panfil}},\ }\href {https://doi.org/10.1103/3vp9-dpws} {\bibfield  {journal}
  {\bibinfo  {journal} {Phys. Rev. Lett.}\ }\textbf {\bibinfo {volume} {137}},\
  \bibinfo {pages} {076502} (\bibinfo {year} {2026})}\BibitemShut {NoStop}%
\bibitem [{\citenamefont {Brockmann}\ \emph {et~al.}(2014)\citenamefont
  {Brockmann}, \citenamefont {De~Nardis}, \citenamefont {Wouters},\ and\
  \citenamefont {Caux}}]{Brockmann2014Odd}%
  \BibitemOpen
  \bibfield  {author} {\bibinfo {author} {\bibfnamefont {M.}~\bibnamefont
  {Brockmann}}, \bibinfo {author} {\bibfnamefont {J.}~\bibnamefont
  {De~Nardis}}, \bibinfo {author} {\bibfnamefont {B.}~\bibnamefont {Wouters}},\
  and\ \bibinfo {author} {\bibfnamefont {J.-S.}\ \bibnamefont {Caux}},\ }\href
  {https://doi.org/10.1088/1751-8113/47/34/345003} {\bibfield  {journal}
  {\bibinfo  {journal} {J. Phys. A: Math. Theor.}\ }\textbf {\bibinfo {volume}
  {47}},\ \bibinfo {pages} {345003} (\bibinfo {year} {2014})},\ \Eprint
  {https://arxiv.org/abs/1403.7469} {arXiv:1403.7469} \BibitemShut {NoStop}%
\bibitem [{\citenamefont {Kormos}\ \emph {et~al.}(2014)\citenamefont {Kormos},
  \citenamefont {Collura},\ and\ \citenamefont
  {Calabrese}}]{KormosColluraCalabrese2014}%
  \BibitemOpen
  \bibfield  {author} {\bibinfo {author} {\bibfnamefont {M.}~\bibnamefont
  {Kormos}}, \bibinfo {author} {\bibfnamefont {M.}~\bibnamefont {Collura}},\
  and\ \bibinfo {author} {\bibfnamefont {P.}~\bibnamefont {Calabrese}},\ }\href
  {https://doi.org/10.1103/PhysRevA.89.013609} {\bibfield  {journal} {\bibinfo
  {journal} {Phys. Rev. A}\ }\textbf {\bibinfo {volume} {89}},\ \bibinfo
  {pages} {013609} (\bibinfo {year} {2014})},\ \Eprint
  {https://arxiv.org/abs/1307.2142} {arXiv:1307.2142} \BibitemShut {NoStop}%
\bibitem [{\citenamefont {Fisher}\ and\ \citenamefont
  {Widom}(1969)}]{FisherWidom1969}%
  \BibitemOpen
  \bibfield  {author} {\bibinfo {author} {\bibfnamefont {M.~E.}\ \bibnamefont
  {Fisher}}\ and\ \bibinfo {author} {\bibfnamefont {B.}~\bibnamefont {Widom}},\
  }\href {https://doi.org/10.1063/1.1671624} {\bibfield  {journal} {\bibinfo
  {journal} {J. Chem. Phys.}\ }\textbf {\bibinfo {volume} {50}},\ \bibinfo
  {pages} {3756} (\bibinfo {year} {1969})}\BibitemShut {NoStop}%
\bibitem [{\citenamefont {Leote~de Carvalho}\ and\ \citenamefont
  {Evans}(1994)}]{LeoteDeCarvalhoEvans1994}%
  \BibitemOpen
  \bibfield  {author} {\bibinfo {author} {\bibfnamefont {R.~J.~F.}\
  \bibnamefont {Leote~de Carvalho}}\ and\ \bibinfo {author} {\bibfnamefont
  {R.}~\bibnamefont {Evans}},\ }\href
  {https://doi.org/10.1080/00268979400101491} {\bibfield  {journal} {\bibinfo
  {journal} {Mol. Phys.}\ }\textbf {\bibinfo {volume} {83}},\ \bibinfo {pages}
  {619} (\bibinfo {year} {1994})}\BibitemShut {NoStop}%
\bibitem [{\citenamefont {Kl{\"u}mper}\ and\ \citenamefont
  {P{\^a}{\c{t}}u}(2014)}]{KlumperPatu2014}%
  \BibitemOpen
  \bibfield  {author} {\bibinfo {author} {\bibfnamefont {A.}~\bibnamefont
  {Kl{\"u}mper}}\ and\ \bibinfo {author} {\bibfnamefont {O.~I.}\ \bibnamefont
  {P{\^a}{\c{t}}u}},\ }\href {https://doi.org/10.1103/PhysRevA.90.053626}
  {\bibfield  {journal} {\bibinfo  {journal} {Phys. Rev. A}\ }\textbf {\bibinfo
  {volume} {90}},\ \bibinfo {pages} {053626} (\bibinfo {year} {2014})},\
  \Eprint {https://arxiv.org/abs/1407.4710} {arXiv:1407.4710
  [cond-mat.quant-gas]} \BibitemShut {NoStop}%
\bibitem [{\citenamefont {Cs{\'e}p{\'a}nyi}\ \emph {et~al.}(2026)\citenamefont
  {Cs{\'e}p{\'a}nyi}, \citenamefont {Del Vecchio Del~Vecchio}, \citenamefont
  {Doyon},\ and\ \citenamefont {Kormos}}]{CsepanyiEtAl2026}%
  \BibitemOpen
  \bibfield  {author} {\bibinfo {author} {\bibfnamefont {I.}~\bibnamefont
  {Cs{\'e}p{\'a}nyi}}, \bibinfo {author} {\bibfnamefont {G.}~\bibnamefont {Del
  Vecchio Del~Vecchio}}, \bibinfo {author} {\bibfnamefont {B.}~\bibnamefont
  {Doyon}},\ and\ \bibinfo {author} {\bibfnamefont {M.}~\bibnamefont
  {Kormos}},\ }\bibfield  {journal} {\bibinfo  {journal} {arXiv preprint
  arXiv:2602.00794}\ }\href {https://doi.org/10.48550/arXiv.2602.00794}
  {10.48550/arXiv.2602.00794} (\bibinfo {year} {2026}),\ \Eprint
  {https://arxiv.org/abs/2602.00794} {arXiv:2602.00794 [cond-mat.stat-mech]}
  \BibitemShut {NoStop}%
\bibitem [{\citenamefont {Piroli}\ \emph {et~al.}(2017)\citenamefont {Piroli},
  \citenamefont {Pozsgay},\ and\ \citenamefont
  {Vernier}}]{piroli2017integrable}%
  \BibitemOpen
  \bibfield  {author} {\bibinfo {author} {\bibfnamefont {L.}~\bibnamefont
  {Piroli}}, \bibinfo {author} {\bibfnamefont {B.}~\bibnamefont {Pozsgay}},\
  and\ \bibinfo {author} {\bibfnamefont {E.}~\bibnamefont {Vernier}},\ }\href
  {https://doi.org/10.1016/j.nuclphysb.2017.10.012} {\bibfield  {journal}
  {\bibinfo  {journal} {Nucl. Phys. B}\ }\textbf {\bibinfo {volume} {925}},\
  \bibinfo {pages} {362} (\bibinfo {year} {2017})},\ \Eprint
  {https://arxiv.org/abs/1709.04796} {arXiv:1709.04796} \BibitemShut {NoStop}%
\bibitem [{\citenamefont {Chen}(2020)}]{chen2020exact}%
  \BibitemOpen
  \bibfield  {author} {\bibinfo {author} {\bibfnamefont {H.-H.}\ \bibnamefont
  {Chen}},\ }\href {https://doi.org/10.1016/j.physletb.2020.135631} {\bibfield
  {journal} {\bibinfo  {journal} {Phys. Lett. B}\ }\textbf {\bibinfo {volume}
  {808}},\ \bibinfo {pages} {135631} (\bibinfo {year} {2020})},\ \Eprint
  {https://arxiv.org/abs/2003.02711} {arXiv:2003.02711} \BibitemShut {NoStop}%
\bibitem [{\citenamefont {Sutherland}(1971)}]{10.1063/1.1665585}%
  \BibitemOpen
  \bibfield  {author} {\bibinfo {author} {\bibfnamefont {B.}~\bibnamefont
  {Sutherland}},\ }\href {https://doi.org/10.1063/1.1665585} {\bibfield
  {journal} {\bibinfo  {journal} {J. Math. Phys.}\ }\textbf {\bibinfo {volume}
  {12}},\ \bibinfo {pages} {251} (\bibinfo {year} {1971})}\BibitemShut
  {NoStop}%
\bibitem [{\citenamefont {Bornemann}(2010)}]{Bornemann2010numerical}%
  \BibitemOpen
  \bibfield  {author} {\bibinfo {author} {\bibfnamefont {F.}~\bibnamefont
  {Bornemann}},\ }\href {https://math-mprf.org/journal/articles/id1229/}
  {\bibfield  {journal} {\bibinfo  {journal} {Markov Processes and Related
  Fields}\ }\textbf {\bibinfo {volume} {16}},\ \bibinfo {pages} {803} (\bibinfo
  {year} {2010})}\BibitemShut {NoStop}%
\bibitem [{\citenamefont {Corless}\ \emph {et~al.}(1996)\citenamefont
  {Corless}, \citenamefont {Gonnet}, \citenamefont {Hare}, \citenamefont
  {Jeffrey},\ and\ \citenamefont {Knuth}}]{corless1996lambert}%
  \BibitemOpen
  \bibfield  {author} {\bibinfo {author} {\bibfnamefont {R.~M.}\ \bibnamefont
  {Corless}}, \bibinfo {author} {\bibfnamefont {G.~H.}\ \bibnamefont {Gonnet}},
  \bibinfo {author} {\bibfnamefont {D.~E.~G.}\ \bibnamefont {Hare}}, \bibinfo
  {author} {\bibfnamefont {D.~J.}\ \bibnamefont {Jeffrey}},\ and\ \bibinfo
  {author} {\bibfnamefont {D.~E.}\ \bibnamefont {Knuth}},\ }\href
  {https://doi.org/10.1007/BF02124750} {\bibfield  {journal} {\bibinfo
  {journal} {Advances in Computational Mathematics}\ }\textbf {\bibinfo
  {volume} {5}},\ \bibinfo {pages} {329} (\bibinfo {year} {1996})}\BibitemShut
  {NoStop}%
\bibitem [{\citenamefont {Sarkar}\ and\ \citenamefont
  {Pereira}(1995)}]{sarkar1995using}%
  \BibitemOpen
  \bibfield  {author} {\bibinfo {author} {\bibfnamefont {T.~K.}\ \bibnamefont
  {Sarkar}}\ and\ \bibinfo {author} {\bibfnamefont {O.}~\bibnamefont
  {Pereira}},\ }\href {https://doi.org/10.1109/74.370583} {\bibfield  {journal}
  {\bibinfo  {journal} {IEEE Antennas and Propagation Magazine}\ }\textbf
  {\bibinfo {volume} {37}},\ \bibinfo {pages} {48} (\bibinfo {year}
  {1995})}\BibitemShut {NoStop}%
\bibitem [{\citenamefont {Dinpajooh}\ \emph {et~al.}(2024)\citenamefont
  {Dinpajooh}, \citenamefont {Intan}, \citenamefont {Duignan}, \citenamefont
  {Biasin}, \citenamefont {Fulton}, \citenamefont {Kathmann}, \citenamefont
  {Schenter},\ and\ \citenamefont {Mundy}}]{10.1063/5.0238708}%
  \BibitemOpen
  \bibfield  {author} {\bibinfo {author} {\bibfnamefont {M.}~\bibnamefont
  {Dinpajooh}}, \bibinfo {author} {\bibfnamefont {N.~N.}\ \bibnamefont
  {Intan}}, \bibinfo {author} {\bibfnamefont {T.~T.}\ \bibnamefont {Duignan}},
  \bibinfo {author} {\bibfnamefont {E.}~\bibnamefont {Biasin}}, \bibinfo
  {author} {\bibfnamefont {J.~L.}\ \bibnamefont {Fulton}}, \bibinfo {author}
  {\bibfnamefont {S.~M.}\ \bibnamefont {Kathmann}}, \bibinfo {author}
  {\bibfnamefont {G.~K.}\ \bibnamefont {Schenter}},\ and\ \bibinfo {author}
  {\bibfnamefont {C.~J.}\ \bibnamefont {Mundy}},\ }\href
  {https://doi.org/10.1063/5.0238708} {\bibfield  {journal} {\bibinfo
  {journal} {The Journal of Chemical Physics}\ }\textbf {\bibinfo {volume}
  {161}},\ \bibinfo {pages} {230901} (\bibinfo {year} {2024})}\BibitemShut
  {NoStop}%
\bibitem [{\citenamefont {Adar}\ \emph {et~al.}(2019)\citenamefont {Adar},
  \citenamefont {Safran}, \citenamefont {Diamant},\ and\ \citenamefont
  {Andelman}}]{PhysRevE.100.042615}%
  \BibitemOpen
  \bibfield  {author} {\bibinfo {author} {\bibfnamefont {R.~M.}\ \bibnamefont
  {Adar}}, \bibinfo {author} {\bibfnamefont {S.~A.}\ \bibnamefont {Safran}},
  \bibinfo {author} {\bibfnamefont {H.}~\bibnamefont {Diamant}},\ and\ \bibinfo
  {author} {\bibfnamefont {D.}~\bibnamefont {Andelman}},\ }\href
  {https://doi.org/10.1103/PhysRevE.100.042615} {\bibfield  {journal} {\bibinfo
   {journal} {Phys. Rev. E}\ }\textbf {\bibinfo {volume} {100}},\ \bibinfo
  {pages} {042615} (\bibinfo {year} {2019})}\BibitemShut {NoStop}%
\bibitem [{\citenamefont {De~Nardis}\ and\ \citenamefont
  {Caux}(2014)}]{DeNardis_2014}%
  \BibitemOpen
  \bibfield  {author} {\bibinfo {author} {\bibfnamefont {J.}~\bibnamefont
  {De~Nardis}}\ and\ \bibinfo {author} {\bibfnamefont {J.-S.}\ \bibnamefont
  {Caux}},\ }\href {https://doi.org/10.1088/1742-5468/2014/12/P12012}
  {\bibfield  {journal} {\bibinfo  {journal} {Journal of Statistical Mechanics:
  Theory and Experiment}\ }\textbf {\bibinfo {volume} {2014}},\ \bibinfo
  {pages} {P12012} (\bibinfo {year} {2014})}\BibitemShut {NoStop}%
\bibitem [{\citenamefont {Collura}\ \emph {et~al.}(2018)\citenamefont
  {Collura}, \citenamefont {Kormos},\ and\ \citenamefont
  {Calabrese}}]{PhysRevA.97.033609}%
  \BibitemOpen
  \bibfield  {author} {\bibinfo {author} {\bibfnamefont {M.}~\bibnamefont
  {Collura}}, \bibinfo {author} {\bibfnamefont {M.}~\bibnamefont {Kormos}},\
  and\ \bibinfo {author} {\bibfnamefont {P.}~\bibnamefont {Calabrese}},\ }\href
  {https://doi.org/10.1103/PhysRevA.97.033609} {\bibfield  {journal} {\bibinfo
  {journal} {Phys. Rev. A}\ }\textbf {\bibinfo {volume} {97}},\ \bibinfo
  {pages} {033609} (\bibinfo {year} {2018})}\BibitemShut {NoStop}%
\bibitem [{\citenamefont {Slavnov}(2010)}]{Slavnov2010}%
  \BibitemOpen
  \bibfield  {author} {\bibinfo {author} {\bibfnamefont {N.~A.}\ \bibnamefont
  {Slavnov}},\ }\href {https://doi.org/10.1007/s11232-010-0108-1} {\bibfield
  {journal} {\bibinfo  {journal} {Theoretical and Mathematical Physics}\
  }\textbf {\bibinfo {volume} {165}},\ \bibinfo {pages} {1262–1274} (\bibinfo
  {year} {2010})}\BibitemShut {NoStop}%
\bibitem [{\citenamefont {Gamayun}\ and\ \citenamefont
  {Zhuravlev}(2025)}]{GamayunZhuralev}%
  \BibitemOpen
  \bibfield  {author} {\bibinfo {author} {\bibfnamefont {O.}~\bibnamefont
  {Gamayun}}\ and\ \bibinfo {author} {\bibfnamefont {Y.}~\bibnamefont
  {Zhuravlev}},\ }\href {https://doi.org/10.1016/j.physd.2025.134716}
  {\bibfield  {journal} {\bibinfo  {journal} {Physica D: Nonlinear Phenomena}\
  }\textbf {\bibinfo {volume} {479}},\ \bibinfo {pages} {134716} (\bibinfo
  {year} {2025})}\BibitemShut {NoStop}%
\end{thebibliography}%
%

\end{document}